\documentclass[reprint,
superscriptaddress,
amsmath,amssymb,aps,showkeys,showpacs,
twoside,final,secnumarabic,%raggedbottom,
nofootinbib]{revtex4-2}

\usepackage[paperwidth=205mm,paperheight=290mm,top=17mm,bottom=25mm,
inner=17mm,out
er=17mm,
twoside]{geometry}

\usepackage{cmap}
\usepackage[T1,T2A]{fontenc}
\usepackage[utf8]{inputenc}
\usepackage[russian,english]{babel}
\usepackage{color}
\usepackage{graphicx}
\usepackage{dcolumn}
\usepackage{bm} 
\definecolor{ultramarine}{rgb}{0.07, 0.04, 0.56}
\definecolor{cadmiumgreen}{rgb}{0.0, 0.42, 0.24}
\definecolor{indigo(dye)}{rgb}{0.0, 0.25, 0.42}

\usepackage[unicode=true,breaklinks]{hyperref}
\hypersetup{
  colorlinks=true,
  citecolor=green,
  linkcolor=cadmiumgreen,
  urlcolor=indigo(dye),
}
\usepackage{multirow}
\usepackage{url}
\usepackage{breakurl}
\DeclareGraphicsExtensions{.eps}

\begin{document}

\title{Stable cosmologies in Horndeski theory with a vector field and the speed of gravity waves} 

\def\addressb{Institute for Nuclear Research of the Russian Academy of Sciences, 60th October Anniversary Prospect, 7a, 117312 Moscow, Russia}
\def\addressa{Department of Particle Physics and Cosmology, Physics Faculty, M.V. Lomonosov Moscow State University,
Vorobjevy Gory, 119991 Moscow, Russia}

\author{\firstname{M.K.}~\surname{Bakhlova}}
\email[E-mail: ]{bakhlova.mk21@physics.msu.ru}
\affiliation{\addressa}
\author{\firstname{V.E.}~\surname{Volkova}}
\email[E-mail: ]{volkova.viktoriya@physics.msu.ru}
\affiliation{\addressa}
\affiliation{\addressb}

\begin{abstract}
We revisit Horndeski theories with a $U(1)$ vector field, which were recently formulated via Kaluza–Klein compactification of five-dimensional Horndeski theory.
We analyse parity-odd perturbations over a time-dependent, spherically symmetric background of a general form. In particular, we discuss the dipole modes in detail and summarise the set of stability constraints for higher multipoles. 
\end{abstract}

\maketitle
\thispagestyle{plain}

\section{Introduction and summary}

Horndeski theories~\cite{Horndeski:1974wa} and their generalisations (see Ref.~\cite{Kobayashi:2019hrl} for a review) form a broad class of modified gravity models with an extra scalar field non-minimally coupled to the metric.
% In these theories the scalar is non-minimally coupled to metric which
The latter feature generally makes the propagation speed of the tensor modes differ from the speed of light, while this difference is observationally constrained at the level of 
$|{c_{GW}}/{c_{\gamma}}-1| \leq 5 \times 10^{-16}$~\cite{LIGOScientific:2017zic}. 
This constraint has severely limited the viability of Horndeski theories for late-time cosmology, as only a few simple subclasses allow $c_{GW} \eqsim c_{\gamma}$. This appears particularly unfortunate in view of the recently released DESI data~\cite{DESI:2025zgx}, which have revived interest in Horndeski theory as a candidate for dark energy.

However, according to Refs.~\cite{Mironov:2024idn,Mironov:2024umy} some of these limitations on Horndeski theories can be relaxed as soon as one allows a non-minimal coupling of the $U(1)$ gauge field $A_{\mu}$, representing the photon, to the scalar field $\pi$ within Horndeski theory.   
For example, the following form of couplings ensures that the vector and tensor modes propagate at the same speed: 
\begin{equation}\label{eq1} 
\begin{aligned}
% &\phi({\mathcal{L}_2+\mathcal{L}_3+\mathcal{L}_4})+\mathcal{L}_{4A_{\mu}}+\mathcal{L}_{4\phi} = \\
&\mathcal{L}_4^{A_{\mu}} = \int \text{d}^4 x\,\sqrt{-g}\,\phi \, \Bigg[
{G_2(\pi,\,X)+G_3(\pi,\,X) \, \Box \pi} \\
&+ G_4(\pi,\,X)\, \Bigg({ R}-\frac{1}{4}\phi^2\,F^2-2\frac{\Box \phi}{\phi}\Bigg)\\
&+ G_{4,X}(\pi,\,X)\,\Big({(\Box \pi)^2-(\nabla_\mu\nabla_\nu \pi)^2}\\
&+ 2\,\frac{1}{\phi}\, \nabla_\mu\phi \nabla^\mu \pi\,\Box\pi
-  \frac{1}{2}\phi^2\, F_\mu{}^\sigma\, F_{\nu\sigma}\,\nabla^\mu \pi\,\nabla^\nu \pi 
\Big)\Bigg],
\end{aligned}
\end{equation}
where $G_2$, $G_3$, and $G_4$ are some arbitrary functions of the 
Galileon scalar $\pi$ and its kinetic term
$X= -\frac12\: g^{\mu\nu}\pi_{,\mu}\pi_{,\nu}$,
which are characterisitic for Horndeski theories,
while $G_{4,X}=\partial G_4/\partial X$
and $F_{\mu\nu} = \partial_{\mu} A_{\nu} - \partial_{\nu} A_{\mu}$, $F^2\equiv F^{\mu\nu}F_{\mu\nu} $. 
From the technical perspective, scalar-vector-tensor theories like~\eqref{eq1} were obtained in a natural way upon Kaluza-Klein compactification of a five-dimensional quadratic Horndeski theory on a circle (hence, the extra scalar $\phi$ in the action~\eqref{eq1} denotes the dilaton).
A similar compactification approach has also been employed for a subclass of cubic Horndeski theory with $G_5(\pi, X) \equiv G_5(\pi)$~\cite{Mironov:2024idn,Mironov:2024umy} 
(see Refs.~\cite{Mironov:2024wbx,Mironov:2025dzz} for even further generalisations):
% \begin{equation}\label{eq2}
% \begin{aligned}
% &\phi\mathcal{L}_5+\mathcal{L}_{5A_{\mu}}+\mathcal{L}_{5\phi}=\\
% &\int \text{d}^4 x\,\sqrt{-g}\,\phi\,G_5(\pi)\, \Bigg[
% \Bigg( {R^{\mu\nu}-\frac{1}{2}g^{\mu\nu}\,R}\Bigg) 
% \nabla_\mu \nabla_\nu \pi  \\
% &-\frac{1}{2\,\phi}R\, {{\nabla_\mu \phi}\,\nabla^\mu \pi }
% +\frac{1}{\phi}\Bigg(\Box\phi\,\Box\pi-\nabla_\mu\nabla_\nu \phi \nabla^\mu\nabla^\nu \pi\Bigg) \\
% &+\frac{1}{2}\phi^2\,F_{\mu\nu}\,\nabla_\sigma F^{\nu\sigma}\,\nabla^\mu \pi\\
% &+\frac{1}{8}\phi\, F^{\mu\nu}\,F^{\sigma\rho}\bigg(3\,g_{\nu\rho}(-4\,g_{\lambda\mu}\,g_{\beta\sigma}\\
% &+g_{\lambda\beta}\,g_{\mu\sigma})\,\nabla^\lambda \pi \nabla^\beta \phi\\
% &+\phi\, g_{\sigma\mu}\,(-4\,\nabla_\nu\nabla_\rho \pi +g_{\rho\nu}\Box\pi) \bigg)
% \Bigg],
% \end{aligned}
% \end{equation}
\begin{equation}\label{eq2}
\begin{aligned}
% &\phi\mathcal{L}_5+\mathcal{L}_{5A_{\mu}}+\mathcal{L}_{5\phi}=\\
&\mathcal{L}_5^{A_{\mu}} = \int \text{d}^4 x\,\sqrt{-g}\,\phi\,G_5(\pi)\, \Bigg[
% \Bigg( {R^{\mu\nu}-\frac{1}{2}g^{\mu\nu}\,R}\Bigg) 
G^{\mu\nu}\nabla_\mu \nabla_\nu \pi 
-\frac{1}{2\,\phi}R\, {{\nabla_\mu \phi}\,\nabla^\mu \pi }\\
&
+\frac{1}{\phi}\Big(\Box\phi\,\Box\pi-\nabla_\mu\nabla_\nu \phi \nabla^\mu\nabla^\nu \pi\Big) 
% \\
% &
+\frac{\phi^2}{2} F_{\mu\nu}\nabla_\sigma F^{\nu\sigma}\nabla^\mu \pi
\\
&+\frac{\phi}{8}\, F^{\mu\nu}\,F^{\sigma\rho}\bigg(3\,g_{\nu\rho}(-4\,g_{\lambda\mu}\,g_{\beta\sigma}
% \\
% &
+g_{\lambda\beta}\,g_{\mu\sigma})\,\nabla^\lambda \pi \nabla^\beta \phi\\
&+\phi\, g_{\sigma\mu}\,(-4\,\nabla_\nu\nabla_\rho \pi +g_{\rho\nu}\Box\pi) \bigg)
\Bigg],
\end{aligned}
\end{equation}
% where $\mathcal{L}_5$ denotes the standard cubic Horndeski subclass with $G_5(\pi)$.\\
where for any choice of the potential $G_5(\pi)$ the theory features "luminal" gravitational waves, although the speed of light $c_{\gamma}$ is generally modified and differs from unity. 

In this work we aim to analyse the behaviour of the metric and field perturbations over an arbitrary dynamical, spherically symmetric background in theories with actions~\eqref{eq1}-\eqref{eq2}. The choice of dynamical yet inhomogeneous background allows to address the linearized stability of a wide variety of models with both cosmological backgrounds, where in realistic settings inhomogenieties can be significant,  
and spherically symmetric solutions, featuring cosmological asymptotics like an exact Schwarzschild-de Sitter solution. 

A complete stability analysis for an arbitrary time-dependent, spherically symmetric background in theories such as Horndeski is computationally challenging, and even more so in the presence of the vector field. Hence, in this paper we formulate a subset of stability conditions ensuring the absence of ghost and gradient instabilities among odd-parity perturbations. 
In particular, we explicitly derive the quadratic action for dipole modes and demonstrate that there is only one dynamical degree of freedom (DOF) that belongs to the vector field $A_{\mu}$ in Sec.~\ref{sec:dipole} and briefly summarise the results for higher multipoles in Sec.~\ref{sec:lgeq2}. 

% The complete stability analysis for an arbitrary time-dependent, spherically symmetric background in theories like Horndeski is a computationally challenging project. In this paper we formulate a subset of stability conditions ensuring the absence of ghost and gradient instabilities among axial perturbations in the linearized theory.

% In result, we formulate a subset of stability conditions ensuring the absence of ghost and gradient instabilities among axial perturbations in the linearized theory.  

%%%%%%%%%%%%%%%%%%%%%%%%%%%%%%%
\section{Stability analysis: axial modes}
For the subsequent analysis, we consider a time-dependent, spherically symmetric background of the following form:
\begin{equation*}\label{metr}
ds^{2}=-A(t,r)\,dt^{2}+\frac{dr^{2}}{B(t,r)}+J^{2}(t,r)\left(d\theta^{2}+\sin^{2}\theta\,d\varphi^{2}\right),
\end{equation*}
where the metric variables are arbitrary functions of both temporal and radial coordinates. The background fields
% — the Galileon \(\pi\), the dilaton \(\phi\), and the electromagnetic field —
are likewise dynamical and inhomogeneous:
\[
\begin{aligned}
&\pi=\pi(t,r), \quad\phi=\phi(t,r),\\
A_{\mu}&=(A_{0}(t,r),\;A_{1}(t,r),\;0,\;0).
\end{aligned}
\]
The aim of the stability analysis is to describe the behaviour of the metric and other fields perturbations at the linearized level and ensure that there are no pathological modes occuring, while the speeds of the graviton and photon coincide. In what follows we employ the Regge-Wheeler formalism~\cite{ReggeWheeler} which classifies perturbations into the axial (parity odd) and polar (parity even) modes. Since the action~\eqref{eq1}-\eqref{eq2} does not feature parity violating terms the modes of different parity evolve independently. 

% The complete stability analysis for an arbitrary time-dependent, spherically symmetric background in theories like Horndeski is a computationally challenging project, especially in the presence of the vector field. Hence, in this paper we formulate a subset of stability conditions ensuring the absence of ghost and gradient instabilities among odd-parity perturbations. 

%For this configuration of the scalar field and background metric, the kinetic term takes the form:
%\begin{equation}
%X=\frac{\dot{\pi}^{2}}{2A}-\frac{1}{2}B\pi^{\prime}{}^{2},
%\end{equation}
%where the dot and prime denote derivatives with respect to time and the %radial coordinate, respectively.\\

% To derive and compare the propagation speeds of gravitational and electromagnetic waves, we examine linear, time-dependent, inhomogeneous perturbations of both the metric tensor \( g_{\mu\nu} \) and the vector field \( A_{\mu} \). 

% \subsection{Odd-parity perturbations}

In what follows, we
consider perturbations of the metric $h_{\mu\nu}$ and the vector field $\delta A_{\mu}$ only, since the scalar fields do not contribute to the odd-parity sector.
% \begin{equation*}
% g_{\mu\nu} \to g_{\mu\nu} + h_{\mu\nu}, \qquad A_{\mu} \to A_{\mu} + \delta A_{\mu}.
% \end{equation*}
As mentioned above we employ the Regge-Wheeler parametrization, with further expansion in terms of spherical harmonics \( Y_{\ell m}(\theta,\phi) \):
% We focus exclusively on odd-parity modes and their expansion via spherical harmonics \( Y_{\ell m}(\theta,\phi) \):
\begin{align*}
h_{tt} &= 0, \quad h_{tr} = 0, \quad h_{rr} = 0, \\
h_{ta} &= \sum_{\ell,m} h_{0,\ell m}(t,r) E_{ab} \partial^b Y_{\ell m}(\theta, \varphi), \\
h_{ra} &= \sum_{\ell,m} h_{1,\ell m}(t,r) E_{ab} \partial^b Y_{\ell m}(\theta, \varphi), 
% \\
% h_{ab} &= \frac{1}{2} \sum_{\ell,m} h_{2,\ell m}(t,r) \Bigg[ E_a^{\;\;c} \nabla_c \nabla_b Y_{\ell m}(\theta,\varphi)\\
% &~~~~~~~~~~~~~~~~~~~~~+ E_b^{\;\;c} \nabla_c \nabla_a Y_{\ell m}(\theta,\varphi) \Bigg]
\end{align*}
where \( a,b=\theta,\varphi \), \( E_{ab}=\sqrt{\det \gamma}\, \epsilon_{ab} \), \( \gamma_{ab}=\mathrm{diag}(1,\, \sin^2 \theta) \), \( \epsilon_{ab} \) is a completely antisymmetric symbol (\( \epsilon_{\theta\varphi} = 1 \)). Note that 
we have omitted 
$h_{ab}$ 
as it 
vanishes identically for $\ell = 1$ 
or
can be removed by adopting the Regge-Wheeler gauge choice for modes with $\ell \geq 2$.
The perturbation for $A_{\mu}$ reads as follows:
% \footnote{Modes with different ($\ell$, $m$) do not mix and can be studied independently. We also set $m = 0$  without loss of generality and drop the subscripts $\ell$ and $m$ for brevity.}:
\begin{equation*}
\delta A_t = \delta A_r = 0, \quad \delta A_a = \sum_{\ell m} \nu_{\ell m}(t,r) E_{ab} \partial^b Y_{\ell m}(\theta, \varphi). 
\end{equation*}
% Perturbations with different ($\ell$, $m$) do not mix and therefore can be studied independently. 
Without loss of generality we set $m = 0$ and drop the subscripts $\ell$ and $m$ in perturbation variables for brevity.

In what follows, we expand the joint action~\eqref{eq1}-~\eqref{eq2} up to the second order in perturbations $h_{0}$, $h_{1}$ and $\nu$ and consider the dipole mode ($\ell = 1$) and modes with $\ell \geq 2$ separately. 

% In the linear approximation of perturbation equations over a spherically-symmetric background, perturbations with different values of $\ell$, $m$, and parity do not mix and can therefore be studied independently.

% General covariance implies that the metric variables are physical and that some of them can be removed by choosing a specific gauge. For example, in the Regge-Wheeler gauge, one sets \(h_2 = 0\), leaving only $h_0$ and $h_1$ as the non-vanishing variables.\\

% Note that the dipole mode $\ell=1$ requires a separate analysis since $h_{ab}$ vanishes identically, necessitating a different gauge choice.\\
% Furthermore, owing to the spherical symmetry, our calculations set $m = 0$  without loss of generality.

\subsection{Dipole perturbations ($\ell=1$)}
\label{sec:dipole}

% In this work, we are particularly interested in 
% the dipole perturbation case with \( \ell = 1 \) in the odd sector. 

% We analyse the dipole mode separately since it requires different guage fixing choice as compared to higher multipoles \( \ell \geq 1 \). Let us note that at this point we still have a residual gauge freedom.

% Substituting the linearized metric into actions (\ref{eq1}) and (\ref{eq2}), we retain terms up to second order in perturbations. 
The quadratic action for the dipole modes takes the following form after integrating over angular coordinates but before adopting any gauge choice:
\begin{equation}\label{action_dipole}
\begin{aligned}
    S_{h+\nu}^{(2)} = &\int \mathrm{d}t \, \mathrm{d}r \, \Bigg\{ 
    a_3 \left[ \dot{h}_1 - h_0^{\prime} + 2 \left( \frac{J^{\prime}}{J}h_0 - \frac{\dot{J}}{J}h_1 \right) \right]^2 \\
    &+ b_1 \left( \nu^{\prime} h_0 - \dot{\nu} h_1 \right) + b_2 \dot{\nu}^2 + b_3 (\nu^{\prime})^{2} + b_4 \dot{\nu}\nu^{\prime} \\
    &+ 2 b_{5(\ell^2)} \nu^2 + b_{5(m)} \nu^2 \Bigg\},
    \end{aligned}
\end{equation}
% where we have integrated over the angular coordinates. 
where an overdot and prime stand for derivatives $\partial_t$ and $\partial_r$, respectively. 
The coefficients in the action~\eqref{action_dipole} are given by
\begin{equation}\label{coeff}
\begin{aligned}
a_3 &= \sqrt{\frac{B}{A}} \mathcal{H},\quad b_1 = 2\sqrt{\frac{B}{A}} \phi^2 (\dot{A}_1 - A_0') \mathcal{H}, \\
b_2 &= \frac{\phi^2\mathcal{F}}{\sqrt{AB}}, \quad
b_3 = -\phi^2 \sqrt{AB} \mathcal{G}, \quad
b_4 = 2 \sqrt{\frac{B}{A}} \phi^2 \mathcal{J},
\end{aligned}
\end{equation}
with the following auxiliary definitions:
\begin{equation}\label{coeffFG}
\begin{aligned}
\mathcal{F} &= 2\phi \left[ G_4 - G_{4X} \frac{\dot{\pi}^2}{A} - G_{5\pi} \left( X - \frac{\dot{\pi}^2}{A} \right) \right],  \\
\mathcal{G} &= 2\phi \left[ G_4 - 2G_{4X} \left( X - \frac{\dot{\pi}^2}{2A} \right) + G_{5\pi} \left( X - \frac{\dot{\pi}^2}{A} \right) \right],  \\
\mathcal{H} &= 2\phi \left[ G_4 - 2G_{4X} X + G_{5\pi} X \right], \\
\mathcal{J} &= 2\phi \dot{\pi} \pi' (G_{4X} - G_{5\pi}).
\end{aligned}
\end{equation}
%
% Metric perturbations $h_0$ and $h_1$ transform under
% infinitesimal coordinate transformations with an arbitrary function $\Lambda_{lm}(t,r)$ as follows:
% \begin{equation}
% \label{eq:gauge_transformation}
% h_{0} \to h_{0} + \dot{\Lambda} - 2\dfrac{\dot{J}}{J}{\Lambda}, \qquad
% h_{1} \to h_{1} + {\Lambda}^{\prime}
% - 2\dfrac{J'}{J}{\Lambda}.
% \end{equation}
% We still have the full gauge freedom at this point, and
%
Let us note that \(h_0\) in the action~\eqref{action_dipole} is manifestly non-dynamical. 
By varying  the action (\ref{action_dipole}) w.r.t. \(h_1\) and \(h_0\), we derive the corresponding equations of motion. Then we eliminate $h_1$ by an appropriate choice of function $\Lambda_{lm}(t,r)$ in the gauge transformation laws for $h_0$ and $h_1$:
\begin{equation}
\label{eq:gauge_transformation}
h_{0} \to h_{0} + \dot{\Lambda} - 2\dfrac{\dot{J}}{J}{\Lambda}, \qquad
h_{1} \to h_{1} + {\Lambda}^{\prime}
- 2\dfrac{J'}{J}{\Lambda}.
\end{equation}
% Note that after fixing $h_1=0$ we still have a residual gauge freedom $\Lambda = C(t) J^2$. 
Solving the resulting equations for \(h_0\)
% Integrating the equation for \(h_0\) over \(t\) and \(r\), while partially fixing the residual gauge freedom to simplify the answer, 
yields a solution in the following form:
\begin{equation}
\label{eq:h0_solution}
    h_0 = \tilde{C} J^2 \int\frac{\mathrm{d}r}{2J^4 a_3} + J^2\int\frac{\mathrm{d}r}{2J^4 a_3}\int b_1 J^2 \nu' ~\mathrm{d}r,
\end{equation}
where \(\tilde{C}\) is a constant of integration and we have 
got rid of another integration constant by making
use of the residual gauge freedom $\Lambda = C(t) J^2$ that was left after fixing $h_1=0$.
Note that in the case of vanishing vector field $\nu = 0$ in eq.~\eqref{eq:h0_solution} we restore the existing result of Ref.~\cite{Mironov:2024yqa}.
% \begin{equation*} 
% \left\{
% \begin{aligned}
%  h_0 &= \tilde{C} J^2 \int\frac{\mathrm{d}r}{2J^4 a_3} + J^2\int\frac{\mathrm{d}r}{2J^4 a_3}\int b_1 J^2 \nu' ~\mathrm{d}r, \\
%  h_1 &= 0.
% \end{aligned}
% \right.
% \end{equation*}
% In this expression, \(\tilde{C}\) is a constant of integration. \\

According to the action~\eqref{action_dipole}, the sole propagating DOF is the vector field perturbation \(\nu\). 
Upon switching to the Fourier space where $\nu \propto e^{i(\omega t - kr)}$
and considering the high momentum regime,
% In the high-frequency regime, 
the equation for \(\nu\) provides the dispersion relation
% \begin{equation} 
% \begin{aligned}
%  b_2 \ddot{\nu} +  b_3 \nu'' +  b_4 \dot{\nu}' - (2 b_{5(\ell^2)} + b_{5(m)})\nu = 0,
% \end{aligned}
% \end{equation}
\begin{equation}
\label{eq:dispersion}
b_2 \omega^2 + b_3 k^2 - b_4 \omega k= 0,
% + 2 b_{5(\ell^2)} + b_{5(m)} 
 \end{equation}
 where we have omitted the mass terms due to their irrelevance for the high energy modes. 
To avoid the ghost instability we require $b_2 > 0$ or,
% no-ghost condition reads 
see eq.~\eqref{coeff},
\begin{equation}
\label{eq:no-ghost-cond}
\mathcal{F} > 0.
\end{equation}
The dispersion relation~\eqref{eq:dispersion} 
yields the following propagation speeds along the radial direction, written in terms of the variables given in eq.~\eqref{coeff}: 
\begin{align}
\label{eq:speed_r}
c_{r,\nu}^{(\pm)} = \sqrt{\frac{B}{A}} \cdot \frac{\mathcal{J}}{\mathcal{F}} \pm \frac{1}{\mathcal{F}} \sqrt{\mathcal{GF} + \frac{B}{A} \mathcal{J}^2}.
\end{align}
Ensuring the absence of gradient instabilities amounts to requiring the radial speeds $c_{r,\nu}^{(\pm)}$ to be real, hence,
\begin{equation}
\label{eq:no-gradient-cond}
\mathcal{Z} \equiv \mathcal{G} \mathcal{F} + \frac{B}{A} \mathcal{J}^2 > 0.
\end{equation}
% The positivity of $\mathcal{Z}$ ensures that the radial propagation speeds are real, thus preventing any radial gradient instabilities.
% Strict inequalities in the constraints preclude the possibility of strong coupling or degeneracies in the dispersion relations. 

Thus, there is only one dipole mode $\nu$ that is dynamical in the odd-parity sector, which can be associated with one of the polarization modes of the photon. This DOF is healthy provided the constraints~\eqref{eq:no-ghost-cond}
and~\eqref{eq:no-gradient-cond} are satisfied.

\subsection{Perturbations with \( \ell \ge 2 \)}
\label{sec:lgeq2}

The procedure for modes with \(l \geq 2\) can be outlined as follows: one adopts the Regge-Wheeler gauge ($h_{ab} = 0$) and, since $h_0$ is still manisfestly non-dynamical in the starting quadratic action, one could introduce a Lagrange multipler so that the transformed action features only two dynamical DOFs, i.e. the graviton $h$ and the photon $\nu$.
A detailed derivation can be found in Ref.~\cite{KKsph}, while here, for brevity, we present only the results.

The no-ghost and no gradient instabilities conditions as well as the radial propagation speeds for both DOFs with \( \ell \ge 2 \) coincide with those for the dipole mode given in eqs.~\eqref{eq:no-ghost-cond},~\eqref{eq:no-gradient-cond} and~\eqref{eq:speed_r}, respectively. Namely, $c^{+}_{r, h} = c^{+}_{r, \nu}$ and $c^{-}_{r, h} = c^{-}_{r, \nu}$ -- the inward and outward propagation speeds coincide.
However, for higher multipoles there is also propagation in the angular direction and the corresponding speeds for both dynamical DOFs read 
\begin{equation}
\label{eq:speed_ang}
c_{\theta, h}^2= c_{\theta, \nu}^2 = \frac{\mathcal{Z}}{\mathcal{F}\mathcal{H}},
\end{equation}
and provide an additional constraint 
% $\mathcal{H} > 0$, 
\begin{equation}
\label{eq:no-angular}
\mathcal{H} > 0,
\end{equation}
which ensures that $c_{\theta, (h,\nu)}^2 > 0$ and there are no angular gradient instabilities. Hence, eqs.~\eqref{eq:no-ghost-cond},~\eqref{eq:no-gradient-cond} and~\eqref{eq:no-angular} provide a complete set of stability conditions for high energy modes in the odd-parity sector.
% Regarding angular perturbations, the absence of gradient instabilities requires that the angular propagation speed satisfies the following condition:
% \[
% \mathcal{H} > 0.
% \]

In result, both dynamical DOFs in the odd-parity sector propagate with the same radial~\eqref{eq:speed_r} and angular~\eqref{eq:speed_ang} speeds, which demonstrates that the equality $c_{GW} = c_{\gamma}$ indeed holds for theories~\eqref{eq1}-\eqref{eq2} over a dynamical, inhomogeneous background.

\section*{FUNDING}
The work of V.V. was supported by Theoretical
Physics and Mathematics Advancement Foundation “BASIS”.

% \section*{CONFLICT OF INTEREST}
% The authors declare that they have no conflicts of interest.

%%%%%%%%%%%%%%%%%%%%%%%%%%%%%%%%


\begin{thebibliography}{0}%
\makeatletter
\providecommand \@ifxundefined [1]{%
 \@ifx{#1\undefined}
}%
\providecommand \@ifnum [1]{%
 \ifnum #1\expandafter \@firstoftwo
 \else \expandafter \@secondoftwo
 \fi
}%
\providecommand \@ifx [1]{%
 \ifx #1\expandafter \@firstoftwo
 \else \expandafter \@secondoftwo
 \fi
}%
\providecommand \natexlab [1]{#1}%
\providecommand \enquote  [1]{``#1''}%
\providecommand \bibnamefont  [1]{#1}%
\providecommand \bibfnamefont [1]{#1}%
\providecommand \citenamefont [1]{#1}%
\providecommand \href@noop [0]{\@secondoftwo}%
\providecommand \href [0]{\begingroup \@sanitize@url \@href}%
\providecommand \@href[1]{\@@startlink{#1}\@@href}%
\providecommand \@@href[1]{\endgroup#1\@@endlink}%
\providecommand \@sanitize@url [0]{\catcode `\\12\catcode `\$12\catcode `\&12\catcode `\#12\catcode `\^12\catcode `\_12\catcode `\%12\relax}%
\providecommand \@@startlink[1]{}%
\providecommand \@@endlink[0]{}%
\providecommand \url  [0]{\begingroup\@sanitize@url \@url }%
\providecommand \@url [1]{\endgroup\@href {#1}{\urlprefix }}%
\providecommand \urlprefix  [0]{URL }%
\providecommand \Eprint [0]{\href }%
\providecommand \doibase [0]{https://doi.org/}%
\providecommand \selectlanguage [0]{\@gobble}%
\providecommand \bibinfo  [0]{\@secondoftwo}%
\providecommand \bibfield  [0]{\@secondoftwo}%
\providecommand \translation [1]{[#1]}%
\providecommand \BibitemOpen [0]{}%
\providecommand \bibitemStop [0]{}%
\providecommand \bibitemNoStop [0]{.\EOS\space}%
\providecommand \EOS [0]{\spacefactor3000\relax}%
\providecommand \BibitemShut  [1]{\csname bibitem#1\endcsname}%
\let\auto@bib@innerbib\@empty
%</preamble>
\end{thebibliography}%


\begin{thebibliography}{}
%article
% \bibitem{ReggeWheeler}
% E. De Sanctis, M. Anghinolfi, G. P. Capitani, et al.,
% Phys. Rev. C 34, 413 (1986). https://doi.org/10.1103/PhysRevC.34.413.

\bibitem{Horndeski:1974wa}
G.~W.~Horndeski,
% ``Second-order scalar-tensor field equations in a four-dimensional space,''
Int. J. Theor. Phys. \textbf{10} (1974), 363-384
 https://doi:10.1007/BF01807638.

 \bibitem{Kobayashi:2019hrl}
T.~Kobayashi,
%``Horndeski theory and beyond: a review,''
Rept. Prog. Phys. \textbf{82} (2019) no.8, 086901
 https://doi:10.1088/1361-6633/ab2429.
% [arXiv:1901.07183 [gr-qc]].

\bibitem{LIGOScientific:2017zic}
B.~P.~Abbott \textit{et al.} [LIGO Scientific, Virgo, Fermi-GBM and INTEGRAL],
% ``Gravitational Waves and Gamma-rays from a Binary Neutron Star Merger: GW170817 and GRB 170817A,''
Astrophys. J. Lett. \textbf{848} (2017) no.2, L13
 https://doi:10.3847/2041-8213/aa920c.

%DESI
\bibitem{DESI:2025zgx}
M.~Abdul Karim \textit{et al.} [DESI],
%``DESI DR2 results. II. Measurements of baryon acoustic oscillations and cosmological constraints,''
Phys. Rev. D \textbf{112} (2025) no.8, 083515
 https://doi:10.1103/tr6y-kpc6.

\bibitem{Mironov:2024idn}
S.~Mironov, A.~Shtennikova and M.~Valencia-Villegas,
%``Reviving Horndeski after GW170817 by Kaluza-Klein compactifications,''
Phys. Lett. B \textbf{858} (2024), 139058
https://doi:10.1016/j.physletb.2024.139058.

\bibitem{Mironov:2024umy}
S.~Mironov, A.~Shtennikova and M.~Valencia-Villegas,
%``Higher derivative scalar-vector-tensor theories from Kaluza-Klein reductions of Horndeski theory,''
Phys. Rev. D \textbf{111} (2025) no.2, 024028
https://doi:10.1103/PhysRevD.111.024028.

\bibitem{Mironov:2024wbx}
S.~Mironov, A.~Shtennikova and M.~Valencia-Villegas,
%``Luminal scalar-tensor theories for a not so dark dark energy,''
Phys. Rev. D \textbf{111} (2025) no.10, 10
https://doi:10.1103/PhysRevD.111.L101501.

\bibitem{Mironov:2025dzz}
S.~Mironov, A.~Shtennikova and M.~Valencia-Villegas,
%``Ghost-free, gauge invariant SVT generalizations of Horndeski theory,''
Eur. Phys. J. C \textbf{85} (2025) no.12, 1378
https://doi:10.1140/epjc/s10052-025-15125-6.

\bibitem{ReggeWheeler}
  T.~Regge and J.~A.~Wheeler,
  % ``Stability of a Schwarzschild singularity,''
  Phys.\ Rev.\  {\bf 108} (1957) 1063
 https://doi:10.1103/PhysRev.108.1063.   

\bibitem{Mironov:2024yqa}
S.~Mironov, M.~Sharov and V.~Volkova,
%``Linear stability of a time-dependent, spherically symmetric background in beyond Horndeski theory and the speed of gravity waves,''
Eur. Phys. J. C \textbf{85} (2025) no.1, 50
https://doi:10.1140/epjc/s10052-024-13730-5.

\bibitem{KKsph}
 S.~Mironov, M.~Sharov and V.~Volkova,
%``Time-dependent, spherically symmetric background in Kaluza-Klein compactified Horndeski theory and the speed of gravity waves,''
 JCAP \textbf{09} (2025), 047 https://doi:10.1088/1475-7516/2025/09/047.

\end{thebibliography}
\end{document}